# Single-pixel computational spectroscopy via reconfigurable multimode-fiber encoding

*Dongxu Zhu,[1] Sen Geng,[1] Yuanhao Li,[1] Maohan Li,[1] Cong Jiang,[1] Zheng Hu,[1] Rui Zhu,[1] Xiangze Ma,[1] Xiuxiu Zhang,[1] Zhuoren Wan [1,2,3*], Ming Yan [1,2,3*] and Heping Zeng[1,2]*

[1]State Key Laboratory of Precision Spectroscopy, and Hainan Institute, East China Normal University, Shanghai 200062, China

[2]Chongqing Key Laboratory of Precision Optics, Chongqing Institute of East China Normal University, Chongqing 401120, China

[3]Collaborative Innovation Center of Extreme Optics, Shanxi University, Taiyuan, Shanxi 030006, China

*Corresponding authors: Zhuoren Wan (zrwan@lps.ecnu.edu.cn); Ming Yan (myan@lps.ecnu.edu.cn)

**Abstract:** Single-pixel computational spectroscopy offers a powerful approach to molecular spectroscopy and remote sensing, yet achieving sub-picometer spectral resolution remains challenging. Here, we demonstrate single-pixel computational spectroscopy with sub-correlation-width super-resolution enabled by reconfigurable multimode-fiber (MMF) encoding. By reconfiguring the modal excitation while maintaining a fixed projection onto a single-mode fiber, we generate diverse wavelength-dependent intensity responses that serve as encoding patterns for computational spectral reconstruction. In a broadband configuration, we reconstruct spectra spanning 60 nm (1540–1600 nm) using only 2.5% of the available modulation states, with a residual standard deviation below 8%. In a separate high-resolution configuration, we track single-frequency laser shifts in 2 MHz increments and resolve two spectral lines separated by 30 MHz (0.24 pm), corresponding to approximately half the nominal MMF correlation width. These results demonstrate both broadband spectral reconstruction and sub-correlation-width resolution in a single-pixel architecture, offering a versatile approach to high-resolution computational spectroscopy.

**Keywords:** single-pixel computational spectroscopy, sub-picometer spectral resolution, reconfigurable multimode-fiber encoding, compressive sensing

## 1. Introduction

High-resolution optical spectroscopy is essential for identifying molecular fingerprints in complex gas mixtures, with applications ranging from atmospheric monitoring and industrial emission analysis to breath diagnostics.[1-3] Frequency-swept laser spectroscopy offers high frequency resolution and precision, but is often limited in spectral coverage and measurement efficiency,[4] making it challenging to identify multiple species. Fourier-transform spectroscopy offers broad spectral coverage, although its resolution is constrained by the maximum optical path difference.[5] Optical frequency combs have enabled important advances in broadband precision spectroscopy.[6] In particular, dual-comb spectroscopy combines broad spectral coverage with high frequency resolution and rapid acquisition,[7-14] yet maintaining mutual coherence between two frequency combs often requires sophisticated stabilization or phase-correction techniques, increasing system complexity and imposing stringent requirements on control.[15] Therefore, there is an urgent need to develop broadband, high-resolution spectroscopic techniques.

Spatially dispersive spectrometers enable broadband measurements, with high-dispersion elements such as virtually imaged phased arrays (VIPAs) providing enhanced spectral resolution. A VIPA-based, mode-programmable frequency-comb spectrometer demonstrated 100 MHz (~0.8 pm at 1550 nm) resolution over a 10 nm bandwidth.[16] However, this approach requires a frequency-comb source, while the spectral resolution for arbitrary input spectra remains limited by the optical response of the dispersive system. Meanwhile, spectral super-resolution techniques based on random lasers and tunable Fabry–Pérot filters have enabled the recovery of spectral features beyond the nominal instrumental resolution. [17-21] However, these methods typically achieve resolution on the order of tens of pm by adding optical modules to conventional spectrometers, increasing system complexity. Alternatively, multimode-fiber (MMF) spectroscopy enables spectral reconstruction from calibrated, wavelength-dependent speckle patterns. Sub-pm spectral resolution has been demonstrated in MMF spectroscopy.[22-32] However, conventional MMF spectrometers typically rely on cameras for spatially resolved speckle detection, complicating miniaturization and increasing detection costs, particularly in the near- and mid-infrared regions.

Single-pixel computational spectroscopy enables spectral reconstruction from sequential intensity measurements under diverse spectral encodings. [33-35] Programmable photonic circuits have demonstrated pm-level spectral resolution using single-pixel detection. [36-41] Wavefront shaping in an MMF has also enabled single-pixel spectral reconstruction, with a reported two-line separation of 20 pm near 1550 nm. [42] Nevertheless, achieving sub-pm spectral reconstruction in single-pixel computational spectrometers remains challenging.

Here, we demonstrate single-pixel, high-resolution computational spectroscopy using reconfigurable MMF encoding. By controlling modal excitation through the position and angle of the incident beam, we generate diverse spectral responses via fixed single-mode projection. Computational inversion of multi-state measurements exploits subtle differences between highly correlated spectral signatures, enabling reconstruction beyond the nominal resolution estimated from the spectral correlation width. We reconstruct spectra spanning 60 nm (1540–1600 nm) using only 2.5% of the calibrated modulation states, with a residual standard deviation below 8%. In a separate high-resolution configuration, single-frequency shifts are tracked in 2 MHz increments, 5× finer than the 10 MHz calibration step, and two spectral lines separated by 30 MHz (0.24 pm) are reconstructed, approximately half of the nominal resolution of ~63 MHz. These results highlight the potential of reconfigurable MMF for compressive spectral acquisition and computational super-resolution using single-pixel detection.

## 2. Working principle

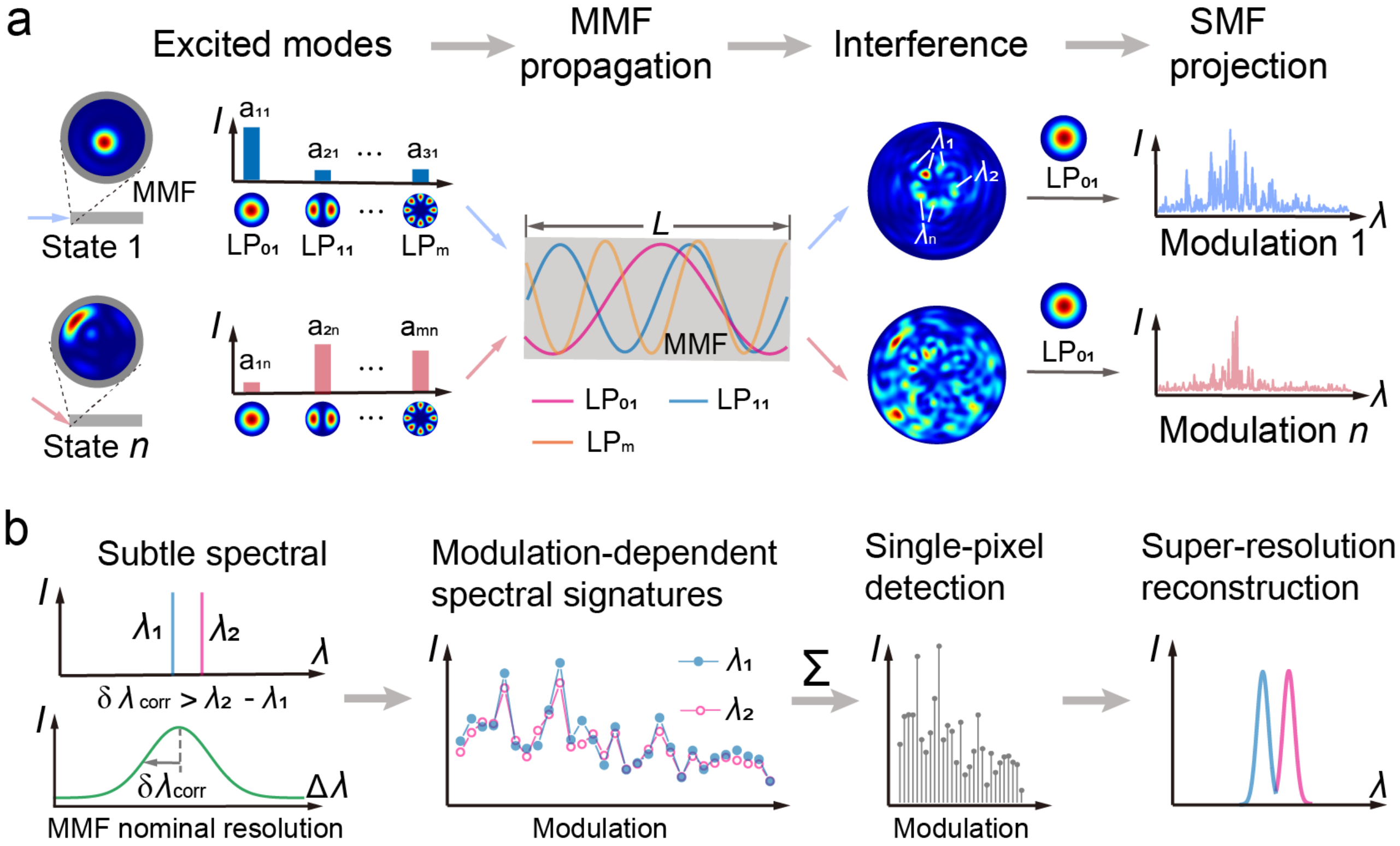

**Figure 1**. (a) Reconfigurable MMF spectral encoding. LP, linearly polarized mode; MMF, multimode fiber; $I$, intensity; SMF, single-mode fiber; $\lambda$, wavelength; $a_{mn}$, excitation coefficient of the $m$-th mode under the $n$-th input state; $L$, length. (b) Sub-correlation-width super-resolution reconstruction. $\delta\lambda_{corr}$, the nominal resolution of MMF spectrometer, defined as the half-width at half-maximum (HWHM) of the spectral correlation function. [23,26] $\Delta\lambda$, the wavelength shift used to calculate the spectral autocorrelation function.

The operating principle of the proposed spectrometer is illustrated in **Figure 1**. Adjusting the position and angle of the beam incident on the MMF changes the excitation coefficients of its guided modes (Figure 1a). Wavelength-dependent modal interference, combined with fixed projection onto the fundamental mode of a single-mode fiber (SMF), generates distinct spectral intensity responses under different modulation states (see Note S1 for the theoretical derivation). [43, 44] When the wavelength separation is below the characteristic spectral correlation width, the corresponding multi-state intensity responses remain highly correlated but exhibit subtle differences (Figure 1b). These differences can be exploited through multi-state single-pixel measurements and computational inversion to achieve sub-correlation-width super-resolution spectral reconstruction.

The measurement process can be described by the discretized linear model:[45]

$$\mathbf{y} = \mathbf{As} \tag{1}$$

in which $\mathbf{y}$ is the vector of single-pixel intensity measurements, $\mathbf{A}$ is the calibrated spectral encoding matrix, and $\mathbf{s}$ represents the unknown input spectrum.

By incorporating the calibrated spectral encoding matrix and appropriate spectral priors, spectral reconstruction can be formulated as a regularized inverse problem:

$$\hat{\mathbf{s}} = \arg\min\left[\left\|\mathbf{As} - \mathbf{y}\right\|_2^2 + \mu R \ \ \mathbf{s} \ \ \right] \tag{2}$$

where $R(\mathbf{s})$ is a regularization term selected according to the characteristics of the target spectrum, and $\mu$ is the regularization parameter. Here, an adaptive spectral reconstruction algorithm is employed to recover the unknown spectrum, with the detailed procedure provided in Figure S1.

## 3. Results

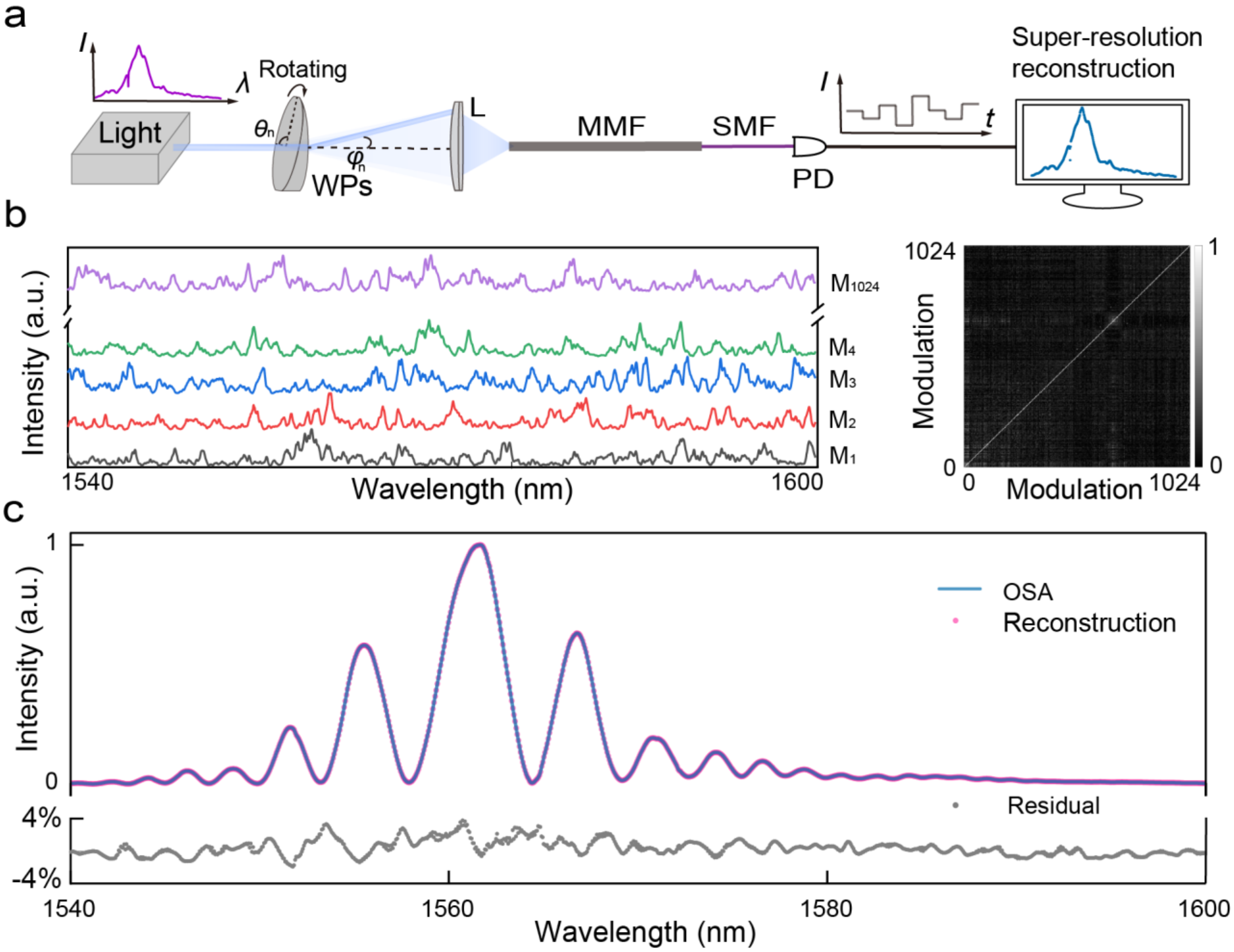

**Figure 2.** Experimental details and spectroscopic validation. (a) Experimental setup. WPs, wedge prisms; L, lens; PD, photodetector; SMF, single-mode fiber; $I$, intensity; $t$, time; $\theta_n$, rotation angle of the wedge prism; $\varphi_n$, corresponding beam-deflection angle in the $n$-th modulation state. (b) Representative spectral encoding responses and their correlation characteristics. Left, representative normalized spectral responses obtained under different modulation states. Right, absolute pairwise correlation matrix of all 1024 calibrated spectral encodings. a.u., arbitrary units; $M_i$, the spectral encoding response corresponding to the $i$-th modulation state. (c) Broadband spectral reconstruction using single-pixel measurements (magenta dots), compared with the reference spectrum (blue line) measured using an optical spectrum analyzer (OSA). The normalized residuals (gray dots) exhibit a standard deviation of 0.9%.

The experimental setup of the proposed single-pixel computational spectrometer is shown in **Figure 2a**. A mode-locked fiber laser operating at a repetition rate of 200.17 MHz served as the broadband light source. The beam passed through two independently rotatable wedge prisms (WPs), each providing a deflection angle of 0.5°, and was focused into a 4-m-long MMF (core diameter: 400 μm; numerical aperture: 0.22) using a fiber-coupling lens (Thorlabs, F240APC-1550). Rotating the WPs varied the beam position and angle at the MMF input, thereby reconfiguring the excitation of guided modes. Theoretical calculations of the beam focusing characteristics and scanning range are provided in Note S2.

For spectral calibration, the MMF output was projected onto the fundamental mode of an SMF, and the transmitted spectra were measured using an optical spectrum analyzer (OSA; YOKOGAWA, AQ6370E) with a resolution of 0.02 nm.

Independent rotation of the two WPs yielded 1024 modulation states. Each measured spectrum was normalized to the reference input spectrum to construct the spectral encoding matrix. Figure 2b shows representative encoding responses and their correlation characteristics. Most correlation coefficients were below 0.3, indicating substantial diversity among the spectral encodings.

To evaluate broadband spectral reconstruction, the laser was amplified using two cascaded backward-pumped fiber amplifiers and spectrally shaped to generate a multipeak test spectrum. The spectrum was reconstructed from single-pixel intensity measurements acquired under different modulation states using the calibrated encoding matrix and an adaptive reconstruction algorithm. As shown in Figure 2c, the reconstructed spectrum over 1540–1600 nm, with a sampling interval of 0.058 nm, agrees well with the OSA reference in peak positions and relative intensities, with a residual standard deviation (SD) of 0.9%.

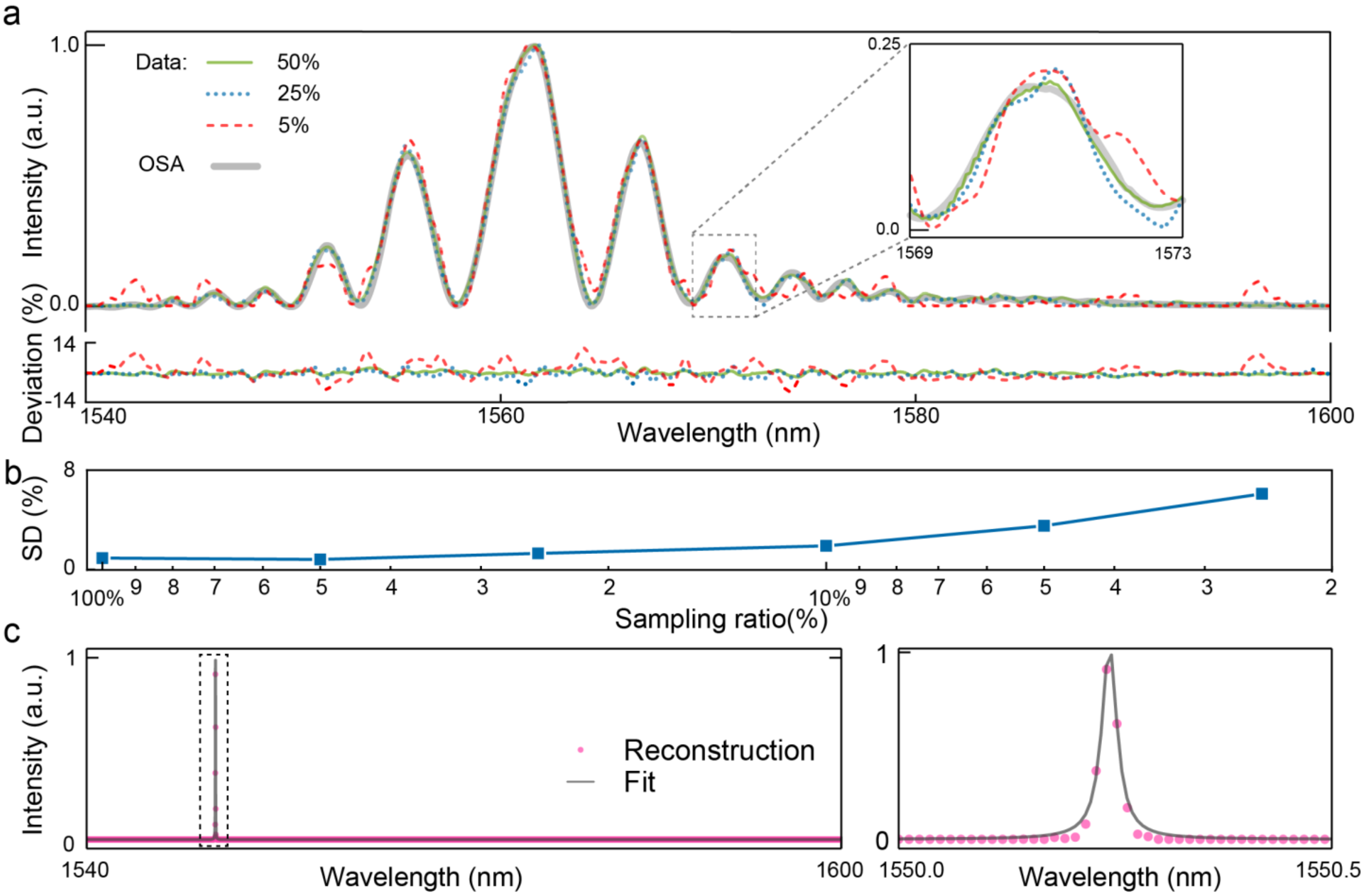

**Figure 3**. Compressive spectral reconstruction and sub-grid spectral estimation. (a) Broadband spectral reconstruction using 50%, 25%, and 5% of the 1024 modulation states, compared with the reference spectrum measured by an optical spectrum analyzer (OSA). The lower panel shows the corresponding normalized reconstruction deviations, and the inset highlights the reconstructed spectral features in a selected wavelength region. (b) Standard deviation (SD) of the normalized reconstruction deviations as a function of the fraction of modulation states used for spectral reconstruction. (c) Sub-grid spectral reconstruction of a narrow-linewidth laser using all 1024 single-pixel measurements. Left, reconstructed spectrum across the 1540–1600 nm wavelength range. Right, magnified view of the reconstructed spectrum (magenta dots) and its fitted profile (gray line).

We evaluated two complementary capabilities of the proposed spectrometer: compressive spectral reconstruction using fewer modulation states on a fixed spectral grid, and fine-grid spectral recovery using a fixed number of measurements.

**Figure 3a** compares broadband spectra reconstructed using 50%, 25%, and 5% of the modulation states with the OSA reference. The main spectral features remain well preserved even at 5% sampling, although deviations increase for weaker peaks and fine details. Figure 3b quantifies reconstruction fidelity using the SD of the normalized reconstruction deviations, which remains below 8% at a sampling ratio as low as 2.5%. These results demonstrate compressive reconstruction of the tested broadband spectrum using substantially fewer measurements than spectral reconstruction points.

We further investigated sub-grid spectral reconstruction using a fixed number of measurements. Using all 1024 modulation states, the reconstruction grid spacing was refined from 0.058 nm to 0.012 nm, yielding 5000 spectral reconstruction points. Figure 3c shows the reconstructed spectrum of a narrow-linewidth laser (NKT Photonics, BASIK X15) over 1540–1600 nm. Lorentzian fitting of the reconstructed peak yields a full width at half maximum (FWHM) of 0.025 nm, narrower than the original grid spacing. This result demonstrates sub-grid spectral recovery without additional measurements, motivating further investigation of closely spaced spectral lines.

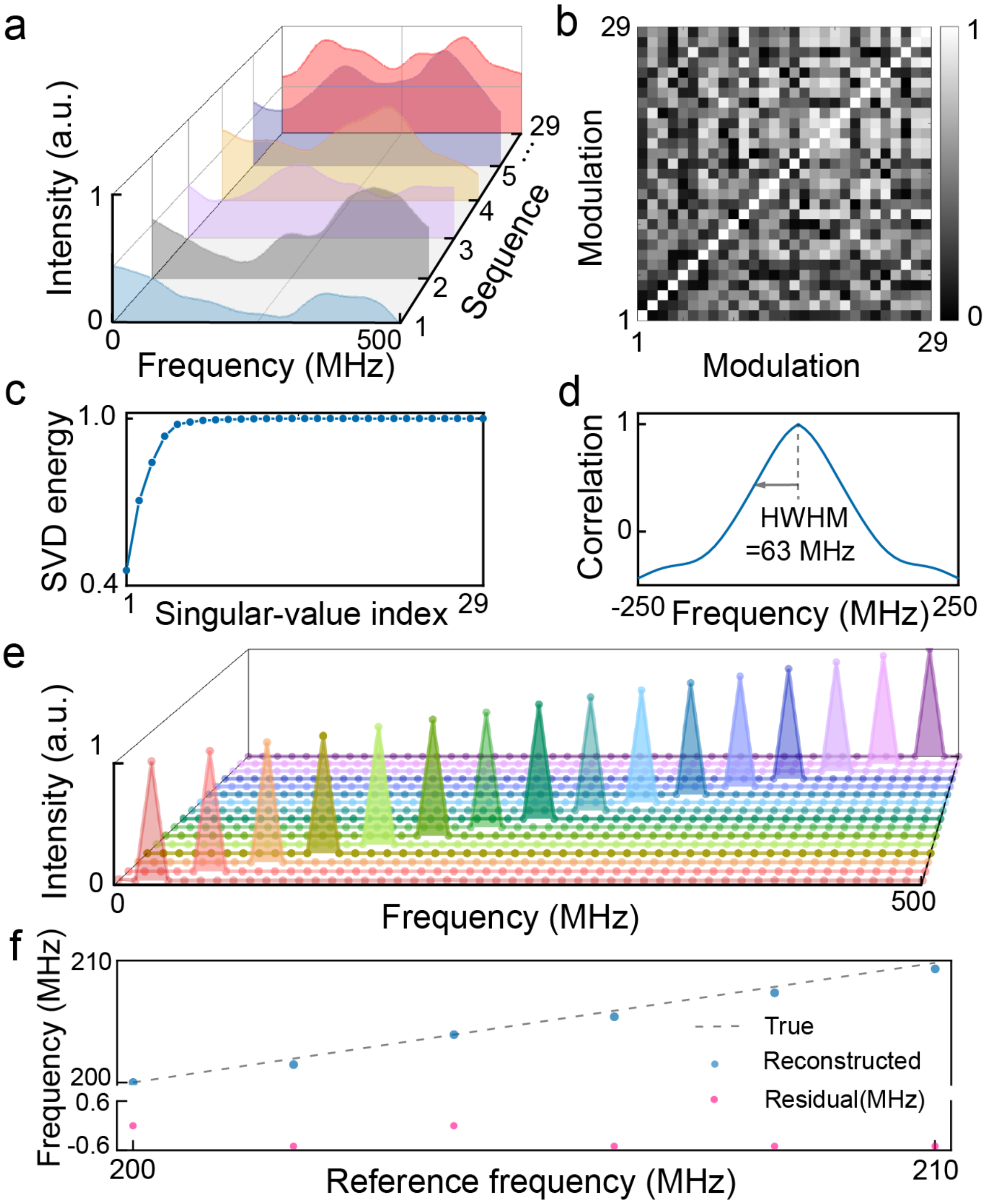

**Figure 4**. Sub-correlation-width single-frequency reconstruction. (a) Representative spectral encoding responses showing distinct frequency-dependent intensity variations. (b) Absolute correlation matrix of the spectral encoding responses under 29 modulation states, ordered according to a correlation-minimizing selection strategy. (c) Cumulative fraction of squared singular values obtained from singular value decomposition (SVD) of the calibrated spectral encoding matrix. (d) Normalized spectral autocorrelation function calculated from the calibrated encoding matrix, exhibiting a half-width at half-maximum (HWHM) of 63 MHz. (e) Single-frequency spectral reconstructions obtained by sequentially tuning a narrow-linewidth laser in 30 MHz increments across a 500 MHz frequency range. Each spectrum is separately reconstructed from 29 single-pixel intensity measurements on a 10 MHz frequency grid. (f) Sub-calibration-step single-frequency tracking in 2 MHz steps. The horizontal and vertical axes represent the reference laser frequency and the reconstructed frequency, respectively. The dashed line indicates ideal agreement, and the lower panel shows the frequency estimation residuals.

To investigate fine frequency discrimination, the 4-m MMF was replaced with a 100-m MMF (core diameter: 105 μm; numerical aperture: 0.22), and a narrow-linewidth laser (NKT Photonics, BASIK X15) operating near 1550 nm was used. The laser frequency was scanned over 500 MHz in 10 MHz steps, with the single-pixel intensity responses recorded under 29 modulation states to calibrate the spectral encoding matrix. **Figure 4a** shows representative spectral encoding responses with distinct frequency-dependent intensity variations. The pairwise correlation matrix (Figure 4b) shows that the first five selected modulation states exhibit absolute cross-correlations below ~0.5, whereas many subsequent states are highly correlated with previously selected ones, indicating partial information redundancy. Singular value decomposition (SVD) further reveals that the five leading singular components account for ~98% of the total matrix energy (Figure 4c). The spectral sensitivity of these encodings was further characterized using the normalized spectral autocorrelation function calculated from the calibrated encoding matrix. As shown in Figure 4d, the central correlation peak exhibits a half-width at half-maximum (HWHM) of ~63 MHz, defining the nominal resolution of the system.

The sub-correlation-width frequency discrimination capability of the system was evaluated using independently measured single-frequency laser inputs at 30 MHz intervals across a 500 MHz range. For each input frequency, the spectrum was reconstructed on a 10 MHz frequency grid from 29 single-pixel intensity measurements using the calibrated spectral encoding matrix. As shown in Figure 4e, the reconstructed peaks accurately track 30 MHz frequency shifts. To reconstruct single-frequency inputs between the 10 MHz calibration points, we interpolated the spectral encoding responses to enable reconstruction on a finer frequency grid. As shown in Figure 4f, the reconstructed peak positions track frequency shifts in 2 MHz steps, demonstrating sub-calibration-step frequency estimation.

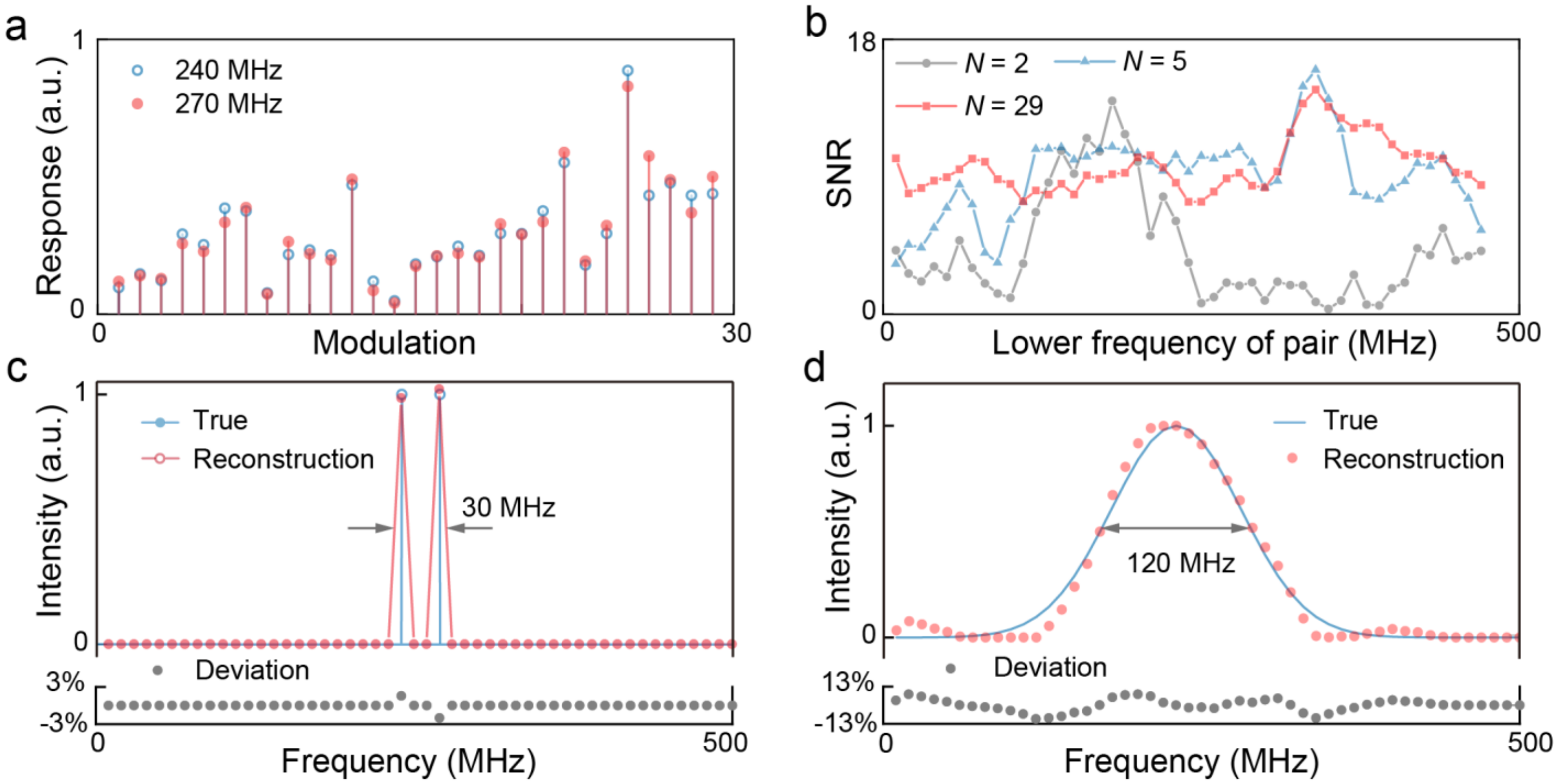

**Figure 5**. Sub-correlation-width spectral discrimination and reconstruction. (a) Measured single-pixel intensity responses of two closely spaced frequencies (240 MHz and 270 MHz) under 29 sequential modulation states, revealing subtle modulation-dependent differences. (b) Frequency-discrimination signal-to-noise ratio (SNR) for frequency pairs separated by 30 MHz across the 500 MHz measurement bandwidth, evaluated using n = 2, 5, and 29 modulation states. The SNR is calculated from the differences between the measured intensity-response fingerprints of the two frequencies relative to the experimentally estimated noise SD, with normalization by the square root of the number of modulation states. (c) Reconstruction of two closely spaced spectral lines separated by 30 MHz. The target spectrum (blue) and reconstructed spectrum (red) are compared, with the corresponding reconstruction deviations shown in the lower panel. (d) Reconstruction of a Gaussian spectrum with a full width at half maximum (FWHM) of 120 MHz. The target spectrum (blue) and reconstructed spectrum (red) are compared, with the corresponding reconstruction deviations shown in the lower panel.

The sub-correlation-width spectral discrimination capability was further examined through the single-pixel intensity responses of closely spaced frequencies. **Figure 5a** shows the measured responses at 240 MHz and 270 MHz across 29 modulation states. Despite their high similarity, subtle but measurable intensity differences remain. The frequency-discrimination signal-to-noise ratio (SNR) was then evaluated for frequency pairs separated by 30 MHz across the 500 MHz range, with modulation states selected in the correlation-minimizing order shown in Figure 4b. As shown in Figure 5b, the SNR is relatively low in certain frequency regions with two states and improves locally with five states, whereas 29 states provide generally higher and more uniform SNR across the measurement bandwidth, despite partial information redundancy.

We further evaluated the ability of the proposed spectrometer to resolve closely spaced spectral lines using a two-line optical input with a frequency separation of 30 MHz (0.24 pm). As shown in Figure 5c, the two spectral lines were clearly resolved, with good agreement between the reconstructed and target spectra. Additional results for different line separations are provided in Figure S2.

For continuous-spectrum reconstruction, composite single-pixel signals were generated by weighting and summing experimentally measured responses at different frequencies according to prescribed target spectra. Figure 5d shows the reconstruction of a Gaussian spectrum with a FWHM of 120 MHz, which agrees well with the target in peak position and overall profile. Results for other spectral widths are provided in Figure S2. These results demonstrate sub-correlation-width spectral reconstruction through multi-state encoding and computational inversion.

**Table 1** Comparison of representative single-pixel computational spectrometers.

| Ref | Method | resolution (pm) | number of spectral encoding states |
| --- | --- | --- | --- |
| [36] | Tunable MDR | 10 | N/A |
| [37] | Programmable MZI–MRR | 30 | 256 |
| [38] | Cascaded MZI | <10 | 729 |
| [39] | Inverse-designed PIC | 0.9 | N/A |
| [40] | Vernier MRR | 0.74 | N/A |
| This work | Reconfigurable MMF | 0.24 | 29 |

Abbreviations: MDR, microdisk resonator; MZI, Mach–Zehnder interferometer; MRR, microring resonator; PIC, photonic integrated circuit; MMF, multimode fiber.

**Table 2** Comparison of representative MMF-based spectrometers.

| Ref | Detector | Fiber length (m) | resolution (pm) | Method |
| --- | --- | --- | --- | --- |
| [22] | Camera | 100 | 1 | Conventional MMF spectroscopy |
| [47] | Camera | 100 | 2 | Mode-division multiplexing |
| [42] | Single-pixel | 20 | 20 | Wavefront shaping |
| [48] | Single-pixel | 150 | 5 | Piezo-controlled bending |
| This work | Single-pixel | 100 | 0.24 | Reconfigurable encoding |

## 4. Discussion

Recent advances in single-pixel computational spectroscopy have demonstrated pm-level spectral resolution using tunable resonators and programmable photonic circuits. As summarized in Table 1, our approach achieves a reconstructed two-line separation of 30 MHz (0.24 pm) using only 29 encoding states, demonstrating fine spectral discrimination with a limited number of single-pixel measurements. Furthermore, our approach extends computational super-resolution to single-pixel MMF spectroscopy. As shown in Table 2, improving the nominal spectral resolution in conventional MMF spectrometers often requires longer fibers, which are more susceptible to environmental perturbations.[49] In contrast, our method exploits reconfigurable modal excitation and fixed single-mode projection to achieve sub-correlation-width spectral reconstruction without spatially resolved detection. The reconstructed two-line separation of 0.24 pm is approximately half of the nominal resolution of 0.50 pm (63 MHz). Notably, this separation is ~4× smaller than the 1 pm two-line separation reported for a conventional 100-m-long MMF spectrometer. [22, 46]

Beyond its demonstrated spectral performance, the proposed architecture offers potential for miniaturization and cost-effective integration. The beam-scanning module could be miniaturized using microelectromechanical systems (MEMS) mirrors and compact fiber-coupling optics. [50] Combined with chip-scale optical frequency combs, [51, 52] this approach may enable compact single-comb spectral analysis, including comb-line discrimination and spectral monitoring. The single-pixel detection scheme also offers potential for mid-infrared molecular fingerprint spectroscopy by avoiding costly infrared detector arrays, provided suitable low-loss fibers, single-mode projection components, and photodetectors are available.

## 5. Conclusion

In conclusion, we have demonstrated a single-pixel computational spectrometer based on reconfigurable MMF encoding. Using different fiber configurations, the system enables compressive spectral reconstruction over a 60 nm bandwidth, computational reconstruction of two spectral lines separated by 30 MHz, and single-frequency tracking in 2 MHz increments, all without spatially resolved detection. With these features, our approach holds promise for compact optical sensing, frequency-comb analysis, and spectral monitoring.

## References

[1] Q. Liang, A. Bisht, A. Scheck, P. G. Schunemann, J. Ye, *Nature* 2025, 638, 941–948.

[2] L. Ort, L. L. Röder, U. Parchatka, R. Königstedt, D. Crowley, F. Kunz, R. Wittkowski, J. Lelieveld, H. Fischer, *Atmos. Meas. Tech*. 2024, 17, 3553–3565.

[3] Q. Wen, Z. Wen, Y. Chen, B. Sun, Z. Huang, M. Yan, H. Zeng, *Nat. Photonics* 2026, 20, 1139–1145.

[4] Y. Wang, L. Hong, C. Zhang, J. Wahlen, J. E. Antonio-Lopez, M. K. Dasa, A. I. Adamu, R. Amezcua-Correa, C. Markos, *Nat. Commun.* 2024, 15, 9427.

[5] M. J. Grotevent, S. Yakunin, D. Bachmann, C. Romero, J. R. Vázquez de Aldana, M. Madi, M. Calame, M. V. Kovalenko, I. Shorubalko, *Nat. Photonics* 2023, 17, 59–64.

[6] M. Li, Y. Xia, Y. Chen, S. Tao, M. He, K. Huang, H. Li, M. Yan, H. Zeng, *Adv. Photonics* 2026, 8, 026015.

[7] Z. Wan, Y. Chen, X. Zhang, M. Yan, H. Zeng, *Light Sci. Appl*. 2025, 14, 257.

[8] X. Ren, H. Dai, D. Li, K. Huang, M. Hu, T. Lv, M. Yan, H. Zeng, *Opt. Lett.* 2020, 45, 776–779.

[9] X. Ren, M. Yan, Z. Wen, H. Ma, R. Li, K. Huang, H. Zeng, *Photoacoustics* 2022, 28, 100403.

[10] R. Li, X. Ren, B. Han, M. Yan, K. Huang, Y. Liang, J. Ge, H. Zeng, *Opt. Lett.* 2022, 47, 5309–5312.

[11] T. Lv, B. Han, M. Yan, Z. Wen, K. Huang, K. Yang, H. Zeng, *ACS Photonics* 2023, 10, 2964–2971.

[12] X. Ren, J. Pan, M. Yan, J. Sheng, C. Yang, Q. Zhang, H. Ma, Z. Wen, K. Huang, H. Wu, H. Zeng, *Nat. Commun.* 2023, 14, 5037.

[13] Z. Wang, H. Ma, J. Luo, M. Yan, K. Huang, J. Fang, J. Ge, H. Zeng, *Nat. Commun.* 2025, 16, 6839.

[14] Y. Chen, J. Xu, Y. Hu, J. Zhang, Z. Wang, X. Ma, M. Li, Z. Wen, M. Yan, H. Zeng, *Laser Photonics Rev.* 2026, 20, e71992.

[15] Z. Chen, M. Yan, T. W. Hänsch, N. Picqué, *Nat. Commun.* 2018, 9, 3035.

[16] D. Zhu, Z. Wan, X. Ma, M. Yan, Y. Chen, M. Yang, Z. Wang, X. Zhang, M. Li, H. Li, K. Huang, Y. Liang, H. Zeng, *arXiv*:2511.16365, 2025.

[17] A. Boschetti, A. Taschin, P. Bartolini, A. K. Tiwari, L. Pattelli, R. Torre, D. S. Wiersma, *Nat. Photonics* 2020, 14, 177–182.

[18] A. Boschetti, L. Pattelli, R. Torre, D. S. Wiersma, *Appl. Phys. Lett.* 2022, 120, 250502.

[19] L. Chen, P. Yang, B. Xie, S. Feng, *J. Opt. Soc. Am. B* 2024, 41, 1069–1075.

[20] M. She, H. Yong, Z. Liu, W. Zhang, *Photonic Sens.* 2026, 16, 9560002.

[21] G. D. Bruce, L. O’Donnell, M. Chen, M. Facchin, K. Dholakia, *Opt. Lett.* 2020, 45, 1926–1929.

[22] B. Redding, M. Alam, M. Seifert, H. Cao, *Optica* 2014, 1, 175–180.

[23] G. Britto Monteiro, C. Perrella, S. K. Scholten, M. Facchin, A. N. Luiten, G. D. Bruce, K. Dholakia, *Nat. Commun.* 2026, DOI: 10.1038/s41467-026-78325-y.

[24] Q. Cen, S. Pian, X. Liu, Y. Tang, X. He, Y. Ma, *eLight* 2023, 3, 9.

[25] H. Chen, W. Tian, M. Zhang, Z. Chen, Y. Tong, *J. Lightwave Technol.* 2025, 43, 10337–10343.

[26] J. Liang, J. Li, Z. Huang, J. He, Y. Guo, X. Ma, Y. Ke, J. Ye, J. Xu, J. Leng, P. Zhou, *Photonics Res*. 2025, 13, 2654–2667.

[27] Z. Huang, J. Liang, J. Ye, J. He, X. Ma, Y. Zhang, Y. Ke, J. Li, J. Xu, J. Leng, S. Jin, P. Zhou, *Opt. Express* 2025, 33, 8055–8064.

[28] J. Liang, J. Ye, Y. Ke, Y. Zhang, X. Ma, J. He, J. Li, J. Xu, J. Leng, P. Zhou, *Appl. Phys. Lett.* 2024, 124, 071111.

[29] B. Jiang, W. Li, H. Wu, C. Chen, C. Li, N. Qu, F. K. Tittel, *Opt. Express* 2026, 34, 14398–14411.

[30] Z. Gao, T. Jiang, M. Zhang, Y. Xiong, H. Wu, M. Tang, *Light: Adv. Manuf.* 2024, 5, 187–194.

[31] Y. Wan, Q. Zhou, L. Ma, X. Fan, Z. He, *Nat. Commun.* 2026, 17, 6341.

[32] F. Feng, J. Gan, P. F. Chen, W. Lin, G. Y. Chen, C. Min, X. Yuan, M. Somekh, *Opt. Commun.* 2022, 522, 128675.

[33] X. He, Y. Li, H. Yu, G. Zhou, L. Ke, H. L. Yip, N. Zhao, *Nat. Electron.* 2024, 7, 694–704.

[34] D. J. Starling, I. Storer, G. A. Howland, *Appl. Opt.* 2016, 55, 5198–5202.

[35] H. Deng, T. Lin, L. Li, R. Zhang, Y. Fan, Z. Xiong, Z. Chen, S. Chen, J. Lu, Z. Ni, *PhotoniX* 2026, 7, 22.

[36] C. Sun, Z. Chen, Y. Ye, K. Lei, H. Ma, M. Wei, R. Tang, J. Wu, H. Lin, L. Li, *Laser Photonics Rev.* 2023, 17, 2200792.

[37] C. Yao, M. Chen, T. Yan, L. Ming, Q. Cheng, R. Penty, *Light Sci. Appl.* 2023, 12, 156.

[38] C. Yao, K. Xu, W. Zhang, M. Chen, Q. Cheng, R. Penty, *Nat. Commun.* 2023, 14, 6376.

[39] H. He, Z. Tu, Y. Wang, H. Zhao, C. Feng, Y. Zhou, Y. Chen, R. Yang, L. Zhang, J. Wu, Q.-F. Yang, L. Chang, *Nat. Commun.* 2026, 17, 9613.

[40] H. Deng, T. Lin, L. Li, R. Zhang, Y. Fan, Z. Xiong, Z. Chen, S. Chen, J. Lu, Z. Ni, *PhotoniX* 2026, 7, 22.

[41] M. Zhang, W. Tian, K. Lu, H. Chen, W. Zhou, Y. Tong, *APL Photonics* 2025, 10, 076109.

[42] S. Kurekci, S. S. Kahraman, E. Yuce, *ACS Photonics* 2023, 10, 2488–2493.

[43] S. Resisi, Y. Viernik, S. M. Popoff, Y. Bromberg, *APL Photonics* 2020, 5, 036103.

[44] W. Zhou, Z. Chen, K. Lu, H. Chen, M. Zhang, W. Tian, Y. Tong, *Optica* 2025, 12, 329–336.

[45] M. R. Peters, D. Mojahed, W. Ma, R. Pestourie, T. Gu, S. G. Johnson, J. Hu, *Photonics Insights* 2025, 4, R10.

[46] N. Coluccelli, M. Cassinerio, B. Redding, H. Cao, P. Laporta, G. Galzerano, *Nat. Commun.* 2016, 7, 12995.

[47] J. Liang, J. Ye, X. Ma, Y. Lu, J. Li, J. Xu, Z. Chen, J. Leng, Z. Jiang, P. Zhou, *Front. Optoelectron.* 2024, 17, 23.

[48] Z. Finkelstein, K. Sulimany, S. Resisi, Y. Bromberg, *APL Photonics* 2023, 8, 036110.

[49] B. Redding, S. M. Popoff, H. Cao, *Opt. Express* 2013, 21, 6584–6600.

[50] C. Duan, Q. Tanguy, A. Pozzi, H. Xie, *Biomed. Opt. Express* 2016, 7, 3345–3354.

[51] B. Shen, L. Chang, J. Liu, H. Wang, Q.-F. Yang, C. Xiang, R. N. Wang, J. He, T. Liu, W. Xie, J. Guo, D. Kinghorn, L. Wu, Q.-X. Ji, T. J. Kippenberg, K. Vahala, J. E. Bowers, *Nature* 2020, 582, 365–369.

[52] A. L. Gaeta, M. Lipson, T. J. Kippenberg, *Nat. Photonics* 2019, 13, 158–169.